\documentclass[11pt]{article}
\usepackage{amsmath,amsthm,amssymb,amscd}
\usepackage{xurl}
\usepackage{hyperref}
\usepackage{geometry}
\usepackage{tikz-cd}
\usepackage{booktabs} 
\usepackage{graphicx} 
\usepackage{multirow}
\usepackage{tikz}
\usepackage{booktabs}
\usetikzlibrary{calc,positioning,3d}
\usepackage[normalem]{ulem} 
\usepackage{imakeidx}
\makeindex
\usepackage[numbers]{natbib}
\usepackage{float}

\usepackage{subfigure}
\usepackage{caption}
\usepackage{svg}

\usepackage{makecell} 
\usepackage{todonotes}

\newtheorem{theorem}{Theorem}[section]
\newtheorem{lemma}[theorem]{Lemma}
\newtheorem{proposition}[theorem]{Proposition}
\newtheorem{corollary}[theorem]{Corollary}
\theoremstyle{definition}
\newtheorem{definition}[theorem]{Definition}
\newtheorem{example}[theorem]{Example}
\newtheorem{remark}[theorem]{Remark}

\numberwithin{equation}{section}

\title{Commutative Algebra Uncovers Pathogens across Viruses and Bacteria}
\author{
Alice Wachira$^{1}$, Ziqin Feng$^{2}$ \thanks{Corresponding author: Ziqin Feng (zzf0006@auburn.edu)}~ and
Guo-Wei Wei$^{1,3,4}$%
\thanks{Corresponding author: Guo-Wei Wei (guowei.wei@uga.edu).}
\\
\small $^{1}$Department of Mathematics, University of Georgia,
Athens, GA 30602, USA.
\\
\small $^{2}$ Department of Mathematics and Statistics,
Auburn University, Auburn, AL, 36849, USA
\\
\small $^{3}$Department of Biochemistry and Molecular Biology,
University of Georgia, Athens, GA 30602, USA.
\\
\small $^{4}$School of Computing,
University of Georgia, Athens, GA 30602, USA.
}
	
	\date{}
\begin{document}
 \maketitle 

\begin{abstract}	    
Comparing pathogen genomes across scales, from small viruses to large bacteria, remains a significant challenge. Here we introduce multiparameter persistent commutative algebra (MPCA), an alignment-free framework that jointly encodes $k$-mer positions and local sequence context. For each $k$-mer, MPCA builds a Vietoris–Rips bifiltration indexed by occurrence distance and local Shannon entropy, and summarizes the resulting $H_0$ persistence module using multigraded Betti numbers or Hilbert functions. On six phylogenetic benchmarks spanning viral, mammalian mitochondrial, and bacterial genomes, MPCA attained a tree purity of 1.00 on every dataset, whereas baseline methods ranged from 0.25 to 1.00 and fragmented lineages most severely on SARS-CoV-2, whose variants are closely related. At finer taxonomic resolution, MPCA resolved four Salmonella enterica subspecies with a mean purity of 0.9524, against 0.8831 for the strongest benchmark. In viral family classification across six NCBI datasets, comprising up to 15,098 genomes in 278 families, MPCA achieved the highest 1-NN accuracy on every dataset (mean 0.913, 7.4 percentage points above the next best method) and generalized to newly deposited genomes with little loss of accuracy. Ablation studies showed that MPCA exceeded every single-parameter variant, indicating that occurrence distance and local entropy carry complementary information. MPCA offers a mathematically principled and extensible framework for genomic analysis, with potential applications across data science. 

\end{abstract}



\clearpage
 \section{Introduction} \label{sec:introduction}

 Analyzing pathogens across genome scales, from small viruses to large bacteria, is essential for understanding the diversity, evolution, and complexity of infectious agents. A cross-genome-scale perspective can reveal conserved biological principles, distinctive genomic signatures, and evolutionary relationships that may remain hidden when pathogens are studied individually or within narrow taxonomic groups. Despite decades effort \cite{wang2002microarray,ristaino2021persistent,tettelin2005genome}, accurate pathogen identification, prediction of emerging viral threats, and the development of broad-spectrum therapeutics and vaccines remain some of the most challenging tasks.
Integrating comparative genomics, mathematical modeling, and AI can uncover patterns of genome organization, gene function, mutation, and host–pathogen interactions may provide a foundation for addressing these challenges.


 Biological sequences in a genome are an organism's complete set of genetic instructions that underpin cellular and organismal functions \cite{liu2026topological,dalla2025nucleotide}. Genome sequence analysis approaches have traditionally relied on multiple sequence alignment methods, including MUSCLE~\cite{muscle10multiple}, MAFFT~\cite{katoh2013mafft} and Clustal~\cite{sievers2011fast}. Although effective for closely related sequences, these methods often struggle with highly divergent sequences, long genomes, and large-scale datasets. Moreover, alignment approaches incur substantial computational and memory cost, thus limiting their scalability for multiscale sequence analysis  ~\cite{zielezinski2017alignment}. Alignment-free approaches provide a complementary strategy by representing
sequences with numerical summaries and comparing those representations
without constructing an explicit alignment. Examples include natural vector method (NVM)~\cite{sun2021geometric}, Jensen-Shannon frequency profile~\cite{sims2009alignment}, Fourier power spectrum (FPS)~\cite{hoang2015new}, feature frequency profiles with Jensen-Shannon divergence (FFP-JS)~\cite{sims2009alignment} feature frequency profiles with Kullback-Leibler divergence (FFP-KL)~\cite{jun2010whole} and Markov k-string (MKS)~\cite{qi2004whole}. For bacterial genomes analysis, alignment-free tools such as Mash estimate genetic distances and identify closely related genomes using compact sketches of $k$-mer sets~\cite{ondov2016mash}. Alignment-free methods have also been used for DNA clustering and phylogenetic analysis through fuzzy-integral similarity and genome-space representations~\cite{saw2019alignment,yu2010novel}. However, existing methods rely primarily on sequence composition or
statistical summaries, which may not fully preserve the positional relationships and higher-order organization of subsequences.


Topological data analysis (TDA) characterizes the shape of data across multiple scales, primarily using persistent homology (PH) to track the emergence and disappearance of topological features along a filtration~\cite{epstein2011topological,liu2025topological}. However, PH does not directly capture geometric shape changes during a filtration when the topology remains unchanged. Persistent Laplacians can provide additional geometric information~\cite{wang2020persistent}. In molecular biology, PH has been applied to characterize protein structure, flexibility, and folding~\cite{xia2014persistent}, as well as evolutionary patterns in viral genomes, including recombination and reassortment~\cite{chan2013topology}. Topological approaches have also been used to compare viral genome
sequences by combining geometric representations of nucleotide
sequences with persistent homology~\cite{nguyen2022topological}. The introduction of topological deep learning (TDL) in 2017~\cite{cang2017topologynet} has combined multiscale topological representations with deep neural networks to capture biomolecular interaction patterns. TDL has achieved strong results in D3R Grand Challenges, a computer-aided drug design competition series  \cite{nguyen2019mathematical}.

Hozumi and Wei introduced $k$-mer topology, which uses persistent homology~\cite{zomorodian2004computing} and persistent Laplacians~\cite{liu2021persistent} to characterize the positional organization of $k$-mers in genomic sequences~\cite{hozumi2026revealing}. By incorporating $k$-mer occurrence positions across filtration scales, this approach captures sequence organization beyond frequency counts~\cite{hozumi2026revealing}. Inspired by this success, topological sequence analysis (TSA) encodes the $k$-mer or segment organization of DNA, RNA, and proteins in topological invariants~\cite{liujian2026topological}.  GrassTop extends $k$-mer topology by assembling multiscale topological and spectral descriptors into low-rank subspaces on a Grassmannian, where genomes can be compared using subspace distances~\cite{wang2026grasstop}. Complementary approaches, such as FPCN, represent genomes as ordered multiscale fragments and use path complexes to model neighboring fragment context~\cite{wachira2026fragment}. Commutative algebra, the study of commutative rings, ideals, and modules, provides a framework for representing combinatorial structure~\cite{eisenbud1995commutative}. Suwayyid and Wei extended this framework to data science through the persistent Stanley-Reisner theory (PSRT) \cite{suwayyid2026persistent}. Commutative Algebra Machine Learning (CAML) applies PSRT to predict protein–ligand and metalloprotein–ligand binding affinities~\cite{feng2025caml}. Nonetheless, current methods remain task-specific  \cite{wee2025review}. It is desirable to develop robust commutative algebraic approaches for genomic analysis.   

This work introduces multiparameter persistent commutative algebra (MPCA) as a   robust framework for  pathogen analysis across genome scales, from small viruses to large bacteria. MPCA combines multiparameter persistence with multigraded commutative algebra to study persistence modules.  It treats algebraic structures themselves as evolving objects across multiple parameters.  We explore the use of MPCA for phylogenetic analysis of viruses and bacteria. We demonstrate that MPCA outperforms competing methods on a wide variety of phylogenetic problems. To further illustrate the power of the proposed MPCA method, we consider the classification of six benchmark datasets from the National Center for Biotechnology Information (NCBI) database. These datasets involve tens of thousands of viral genomes in hundreds of families and their classification poses a challenge for all existing methods. We show that  MPCA significantly outperforms other methods by a  wide margin. 


\section{Results} \label{sec:results}

\subsection{Overview of MPCA}\label{subsec:model_overview}
\begin{figure}[!t]
    \centering
    \includegraphics[width=0.88\linewidth]{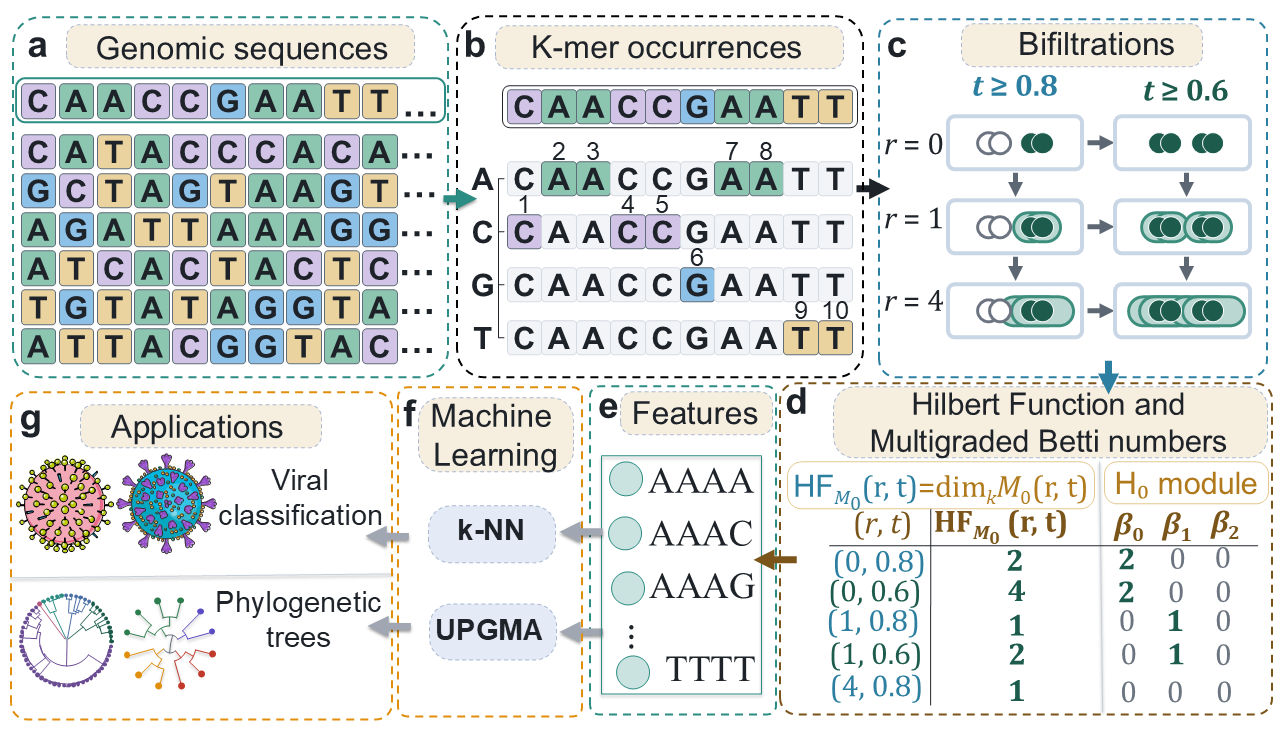}
    \caption{\textbf{Architecture of the MPCA framework.}
\textbf{a} Genomic sequences provide the sequence inputs.
\textbf{b} Occurrence positions of each $k$-mer form point clouds. \textbf{c} Increasing the distance threshold $r$ and decreasing the cutoff $t$ on position-specific scores define a bifiltration. \textbf{d} The Hilbert function $\operatorname{HF}_{M_0}(r,t)$ records the
dimension of the $H_0$ persistence module at each bifiltration grid point, while the multigraded
Betti numbers $\beta_0,\beta_1,\beta_2$ summarize the degrees of its
generators, relations, and higher syzygies. Together, these descriptors
form the topological features.
\textbf{e} The resulting genomic feature vectors provide inputs to $k$-NN and UPGMA \textbf{f}.
These models perform viral classification and phylogenetic reconstruction analysis \textbf{g}, respectively.}
 \label{fig:mpca_flowchart}
\end{figure}

The MPCA workflow for viral classification and phylogenetic reconstruction is shown in Fig.~\ref{fig:mpca_flowchart}. Genome sequences provide the inputs (Fig.~\ref{fig:mpca_flowchart}a). Each sequence is represented by the occurrence positions of its $k$-mers, which yield a one-dimensional point cloud for each distinct $k$-mer (Fig.~\ref{fig:mpca_flowchart}b). For each occurrence, we compute the Shannon entropy of the surrounding 4-mer composition, which captures its local sequence context. A bifiltration is constructed using position distance $r$ and entropy threshold $t$. Positions with scores greater than or equal to $t$ are retained, and pairs separated by at most $r$ are connected. Increasing $r$ and decreasing $t$ yield nested complexes. The resulting $H_0$ two-parameter persistence module is summarized by its Hilbert function and multigraded Betti numbers (Fig.~\ref{fig:mpca_flowchart}d). At each bifiltration grid point, the Hilbert function records the dimension of $H_{0},$ equivalently the number of connected components. The multigraded Betti numbers characterize generators, relations, and higher relations in the persistence module. We combine these descriptors into genome feature vectors (Fig.~\ref{fig:mpca_flowchart}e). These vectors are used for viral classification with a $k$-nearest-neighbour classifier and for phylogenetic reconstruction by computing pairwise distances followed by UPGMA clustering (Fig.~\ref{fig:mpca_flowchart}f).

\subsection{Phylogenetic Analysis}
\subsubsection{Virus Analysis}
Phylogenetic analysis provides a framework for inferring evolutionary
relationships among organisms and the origins of their
lineages~\cite{kapli2020phylogenetic}. For viruses, phylogenetic comparisons can help identify the
geographic origins and spread of outbreak
strains~\cite{gire2014genomic}.
We evaluated MPCA on six sequence benchmarks used in previous
studies~\cite{hozumi2026revealing,suwayyid2026cakr}.
These comprised mammalian mitochondrial genomes and five
viral datasets: human rhinovirus (HRV), SARS-CoV-2, hepatitis E
virus (HEV), influenza A hemagglutinin genes (Influenza), and ebola virus (Ebola). Mammalian mitochondrial genomes are widely used in phylogenetic studies because sequence differences among species provide information for reconstructing evolutionary relationships. Influenza A viruses are
classified by their hemagglutinin (HA) and neuraminidase (NA) surface
proteins and exhibit substantial genetic and antigenic
diversity~\cite{hoang2015new}. The HRV dataset includes sequences from the three major genetic groups which include HRV-A, HRV-B, and HRV-C, enabling phylogenetic analysis across diverse rhinovirus lineages. The SARS-CoV-2 dataset consists of major variant lineages, including Alpha, Beta, Gamma, Delta, Lambda, Mu, GH/490R, and Omicron. The HEV dataset includes four major genotypic groups, which serve as reference lineages for evaluating how accurately MPCA and the benchmark methods recover genotype level clades. The Ebola virus genomes are also annotated by outbreak location and year, enabling comparisons across different outbreaks. A detailed dataset description is
provided in the Supporting Information (Section SI 2).

For every dataset, an unweighted
pair group method with arithmetic mean (UPGMA) tree was constructed from the distance matrix obtained by computing pairwise Euclidean distances between MPCA feature vectors. The quality of the reconstructed trees was evaluated using the tree purity metric introduced in~\cite{suwayyid2026cakr}, which measures how well samples sharing the same label are grouped together in the tree. Let $\mathcal{L}$ denote the set of labels in a phylogenetic tree $T$, and let $S^\ell$
be the set of leaves assigned label $\ell$, with the number of leaves
$n^\ell=|S^\ell|$. The maximal subtrees containing only leaves with
label $\ell$ partition $S^\ell$ into sets
$S^{\ell}_{1},\ldots,S^{\ell}_{m^\ell}$. Tree purity is then defined as
\begin{equation}
\operatorname{Purity}(T)
=
\frac{1}{|\mathcal{L}|}
\sum_{\ell\in\mathcal{L}}
\sum_{i=1}^{m^\ell}
\left(\frac{|S^{\ell}_{i}|}{n^\ell}\right)^2 .
\label{eq:tree-purity}
\end{equation}

Purity is maximized when all leaves with the same label belong to a single pure subtree. Splitting a label across multiple pure subtrees lowers its purity. A tree achieves purity 1 exactly when every label corresponds to one clade.

\begin{figure}[!ht]
    \centering
    \includegraphics[width=1\linewidth]{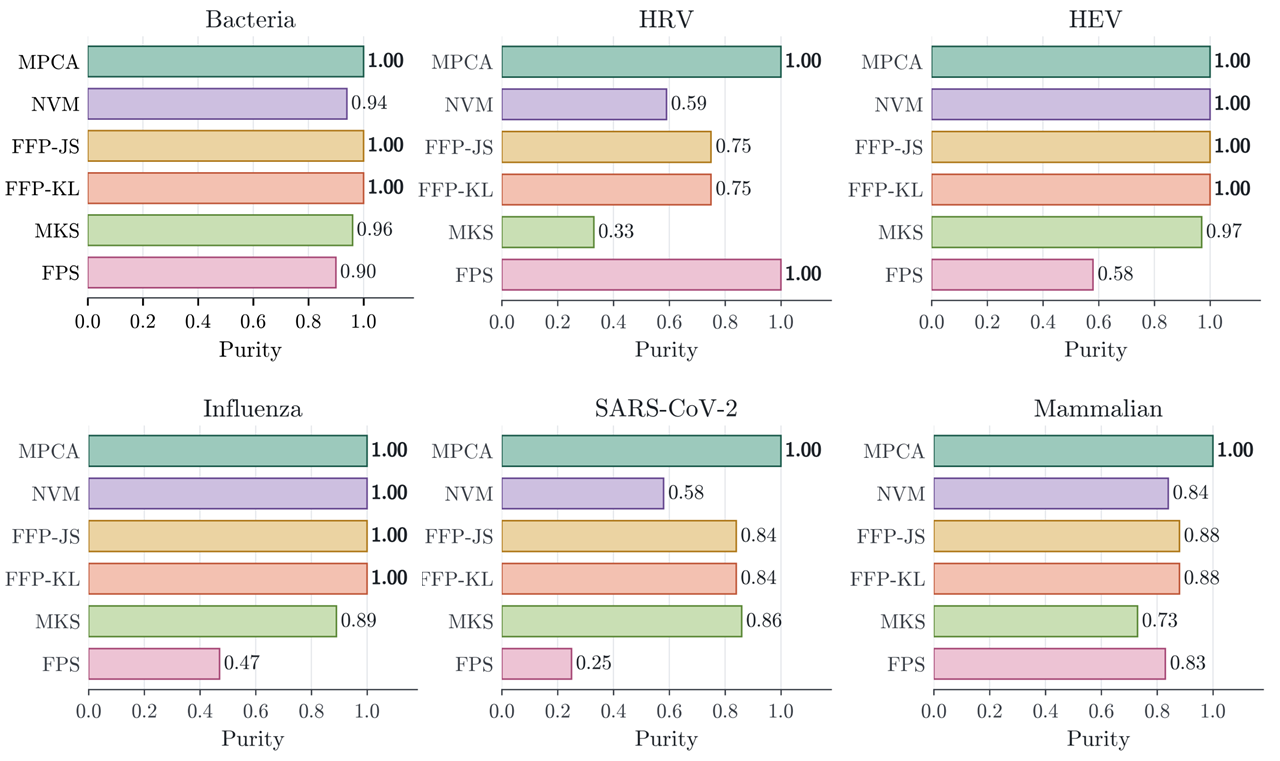}
    \caption{Comparison of phylogenetic tree purities of MPCA and benchmark models.}
    \label{fig:phylogenetic_purity}
\end{figure}

Figure~\ref{fig:phylogenetic_purity} shows the tree purity values for MPCA and the benchmark methods on six datasets. Across the six datasets, MPCA attained a perfect tree purity score of 1.00. Genome samples sharing the same genotype, subtype, species, variant lineage or mammalian order were consistently grouped into a single clade. 

\begin{figure}[!ht]
    \centering
    \includegraphics[width=1\linewidth]{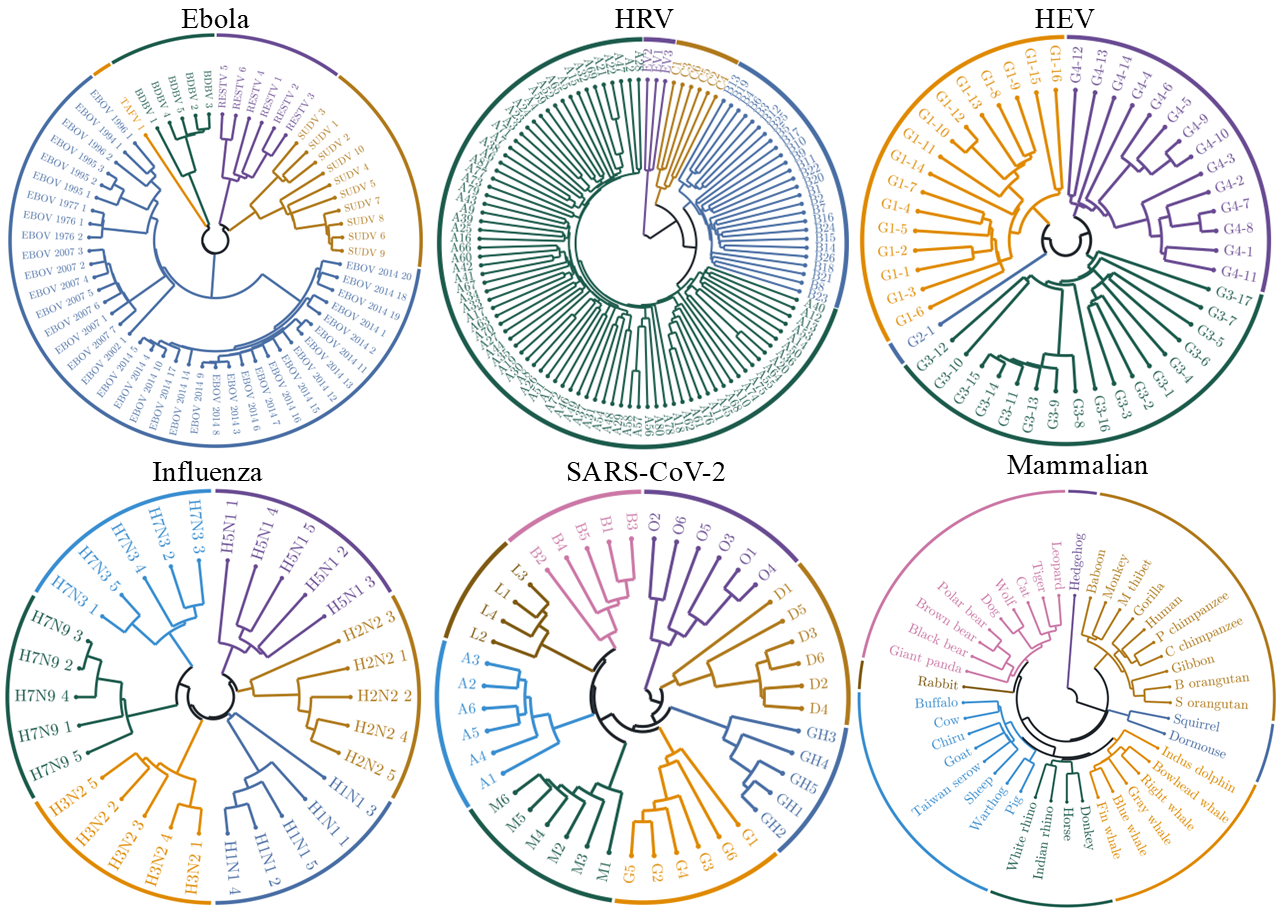}
    \caption{Circular phylogenetic trees reconstructed by MPCA for six datasets. From left to right and top to bottom, the datasets correspond to Ebola virus, human rhinovirus (HRV), hepatitis E virus (HEV), influenza A hemagglutinin genes, SARS-CoV-2, and mammalian mitochondrial genomes. Branches and tip labels are colored according to the reference groups or variant labels associated with each dataset.}
    \label{fig:phylogenetic_trees}
\end{figure}

These results are evident in the circular MPCA trees in Fig.~\ref{fig:phylogenetic_trees}, which show
that sequences sharing the same reference label are grouped into
distinct clusters. On the Ebola dataset, all methods attained a perfect purity score as presented in Supplementary Table~S4. This result likely reflects the substantial genetic divergence among the five ebolavirus species, which makes the species-level groups easier to recover. For the SARS-CoV-2 dataset, MPCA achieved a perfect purity score of 1.00 while the benchmark methods scored purities between 0.25 and 0.86. Since SARS-CoV-2 genomes are highly similar across variant lineages, recovering the known lineage structure is particularly challenging. The lower purity scores indicate that some methods split variant lineages across multiple subtrees instead of grouping them into a single clade. Additionally, baseline performance varied most on HRV, ranging from 0.33 for MKS to 1.00 for FPS. On HEV, four methods had purity scores of at least 0.97, while FPS scored a purity of 0.58. For influenza, NVM and both FFP methods also achieved 1.00, while MKS and FPS scored purities of 0.89 and 0.47, respectively. The mammalian dataset showed lower baseline purities overall, ranging from 0.73 to 0.88, while MPCA retained perfect purity.

\subsubsection{Bacterial Analysis} 
The evolution and diversification of bacteria have played
a major role in shaping the geosphere of the Earth~\cite{wang2025dating}. We evaluated the ability of MPCA to distinguish bacterial families
using 30 complete genomes spanning nine taxonomic families,
namely Bacillaceae, Borreliaceae, Burkholderiaceae,
Clostridiaceae, Desulfovibrionaceae, Enterobacteriaceae,
Rhodobacteraceae, Staphylococcaceae, and Yersiniaceae. Genome lengths range from approximately 0.9~Mb to 5.2~Mb, extending the analysis to
long whole-genome sequences from diverse bacterial groups
\cite{hozumi2026revealing,suwayyid2026cakr}.

MPCA recovered each of the nine bacterial families as a distinct clade, achieving a purity of 1.00 (Fig.~\ref{fig:phylogenetic_purity} and Supplementary Fig. S1). FFP-JS, and FFP-KL
also grouped the families correctly. The remaining baseline methods fragmented at least one family. NVM divided the Enterobacteriaceae
sequences into an Escherichia coli pair and a Shigella flexneri pair (purity of 0.944). FPS split the same
family, and in addition, placed Yersinia pestis Z176003 (Yp4) apart from the other three Y. pestis strains (purity of 0.903). MKS separated Staphylococcus carnosus TM300 (Sc) from S. epidermidis, S. haemolyticus and S. lugdunensis (purity of 0.958).

To assess MPCA at a finer taxonomic scale, we analysed 294 Salmonella enterica genomes from the CAKR study
\cite{suwayyid2026cakr}. The dataset comprised four Salmonella enterica subspecies, with 35 genomes from arizonae, 17 from diarizonae, 194 from enterica, and 48 from salamae. MPCA achieved the highest average purity of 0.9524 (Table~\ref{tab:salmonella_purity}), recovering single pure clades for
arizonae and enterica. The diarizonae assembly was placed
just outside the diarizonae clade, close to it (purity of 0.8893). The salamae assembly
fell outside all other genomes in the tree (purity of 0.9201) as shown in Supplementary Figure S2. Among the benchmark methods, MKS achieved an average purity of 0.8831. FFP-JS and FFP-KL both achieved an average purity of 0.7417, while NVM had the lowest purity of 0.5938. Overall, MPCA outperformed all benchmark methods in resolving the four subspecies.

\begin{table}[ht]
\centering
\caption{Comparison of mean UPGMA tree purity for the 294-genome Salmonella enterica dataset. Benchmark results are from
\cite{suwayyid2026cakr}.}
\label{tab:salmonella_purity}
\begin{tabular}{lccccccc}
\toprule
Method & MPCA  & MKS & FFP-JS & FFP-KL & FPS & NVM \\
\midrule
Purity & \textbf{0.9524} & 0.8831 & 0.7417 & 0.7417 & 0.6920 & 0.5938 \\
\bottomrule
\end{tabular}
\end{table}


\subsection{Viral Family Classification}

We assessed the performance of MPCA on six benchmark datasets derived from
NCBI Virus~\cite{brister2015ncbi}. The datasets include NCBI 2020, NCBI 2022, NCBI 2024, NCBI 2024 All, NCBI 2026 and NCBI 2026 All. NCBI 2020 contains 6,993 genomes
from 83 families~\cite{sun2021geometric}, while NCBI 2022
contains 11,428 genomes from 123 families~\cite{yu2024optimal}.
NCBI 2024 and NCBI 2024 All contain 12,154 genomes from
199 families and 13,645 genomes from 209 families,
respectively~\cite{hozumi2026revealing}.
NCBI 2026 contains 14,149 genomes from 272 families,
while NCBI 2026 All contains 15,098 genomes from
278 families~\cite{wachira2026fragment}.
Dataset collection and filtering procedures are described
in the Supporting Information. 

Classification was evaluated using 1-nearest-neighbour
(1-NN) and 5-nearest-neighbours (5-NN) classifiers. For MPCA, neighbors were identified using Euclidean distances between the multiparameter feature vectors. In the 1-NN classifier, each genome sequence was treated as a query and its closest neighbors were considered. The predicted family labels were taken from the first neighbor from the query sequence. In the second classifier that involved a 5-NN, each query was assigned the most frequent family label among its five nearest training genomes. This evaluation used stratified five fold cross validation repeated over 30 random seeds. Each fold used four subsets for training and the remaining
subset for testing. We only included families containing at least 15 genomes in the 5-NN evaluation. Viral classification performance was evaluated using various metrics including accuracy, balanced accuracy, macro-F1, and macro-precision. The final results for each metric were obtained by averaging the 150 folds evaluations.

Table~\ref{tab:viral_1nn_results} summarizes 1-NN classification accuracy across the six benchmark datasets. MPCA achieves the highest accuracy on every dataset, ranging from 0.899 on NCBI 2026 to 0.940 on NCBI 2020, with a mean accuracy of 0.913. Among the competing methods, FFP-JS and FFP-KL attain the second-highest mean accuracy of 0.839, which is 7.4 percentage points lower than that of MPCA.

\begin{table}[!t]
\centering
\caption{Comparison of 1-NN classification accuracy across the NCBI
benchmark datasets. Boldface indicates the highest accuracy for each
dataset.}
\label{tab:viral_1nn_results}
\setlength{\tabcolsep}{12pt}
\renewcommand{\arraystretch}{1.15}

\resizebox{\textwidth}{!}{%
\begin{tabular}{lcccccc}
\toprule
Dataset
& MPCA
& NVM
& FFP-JS
& FFP-KL
& FPS
& MKS \\
\midrule
NCBI 2020
& \textbf{0.940} & 0.879 & 0.862 & 0.862 & 0.732 & 0.734 \\
NCBI 2022
& \textbf{0.926} & 0.875 & 0.870 & 0.870 & 0.732 & 0.735 \\
NCBI 2024
& \textbf{0.903} & 0.829 & 0.825 & 0.826 & 0.656 & 0.637 \\
NCBI 2024 All
& \textbf{0.907} & 0.825 & 0.832 & 0.832 & 0.647 & 0.647 \\
NCBI 2026
& \textbf{0.899} & 0.585 & 0.819 & 0.818 & 0.619 & 0.638 \\
NCBI 2026 All
& \textbf{0.901} & 0.586 & 0.823 & 0.823 & 0.618 & 0.646 \\ 
\midrule
Average & \textbf{0.913} & 0.763 & 0.839 & 0.839 & 0.667 & 0.673 \\
\bottomrule\\
\end{tabular}%
}
\end{table}

\begin{figure}[!t]
    \centering
    \includegraphics[width=1\linewidth]{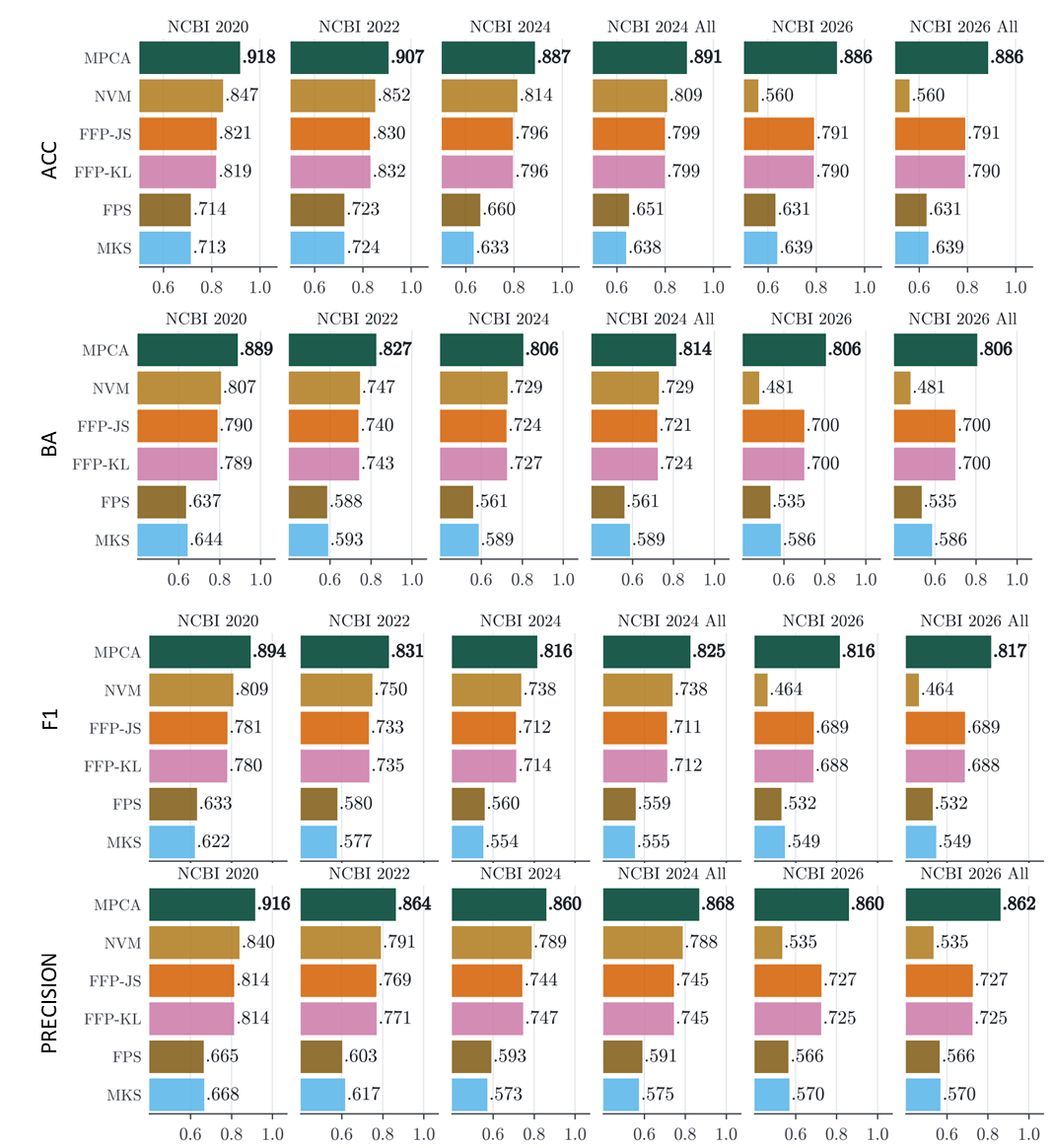}
\caption{Performance of MPCA and five baseline methods in 5-NN viral
family classification on six NCBI datasets. Results are reported in terms of accuracy (ACC), balanced accuracy (BA), macro-F1, and macro-precision. The best performance for each metric is highlighted in bold.}

    \label{fig:viral_5nn}
\end{figure}

Further performance results for MPCA and baseline models using the
5-NN classifier are presented in Fig.~\ref{fig:viral_5nn}. MPCA achieved
the highest accuracy, balanced accuracy, macro-F1, and macro-precision
on all six datasets. On NCBI 2020 and NCBI 2022, MPCA attained accuracies
of 0.918 and 0.907, respectively, representing relative improvements of
$8.4\%$ and $6.5\%$ over NVM, the strongest baseline on both datasets.
On NCBI 2024 and NCBI 2024 All, MPCA achieved accuracies of 0.887 and
0.891, representing improvements of $9.0\%$ and $10.1\%$ over NVM.
On NCBI 2026 and NCBI 2026 All, MPCA achieved an accuracy of 0.886 on
both datasets, a $12.0\%$ improvement over FFP-JS, the strongest baseline
on these datasets. MPCA also attained a balanced accuracy of 0.806 on
both datasets, with macro-F1 scores of 0.816 and 0.817 and
macro-precision scores of 0.860 and 0.862, respectively. Its macro-F1
scores were $18.4\%$ and $18.6\%$ higher than the FFP-JS score of 0.689
on both datasets. Relative improvements were calculated as described in the Supporting Information.

\begin{figure}[!ht]
    \centering
    \includegraphics[width=1\linewidth]{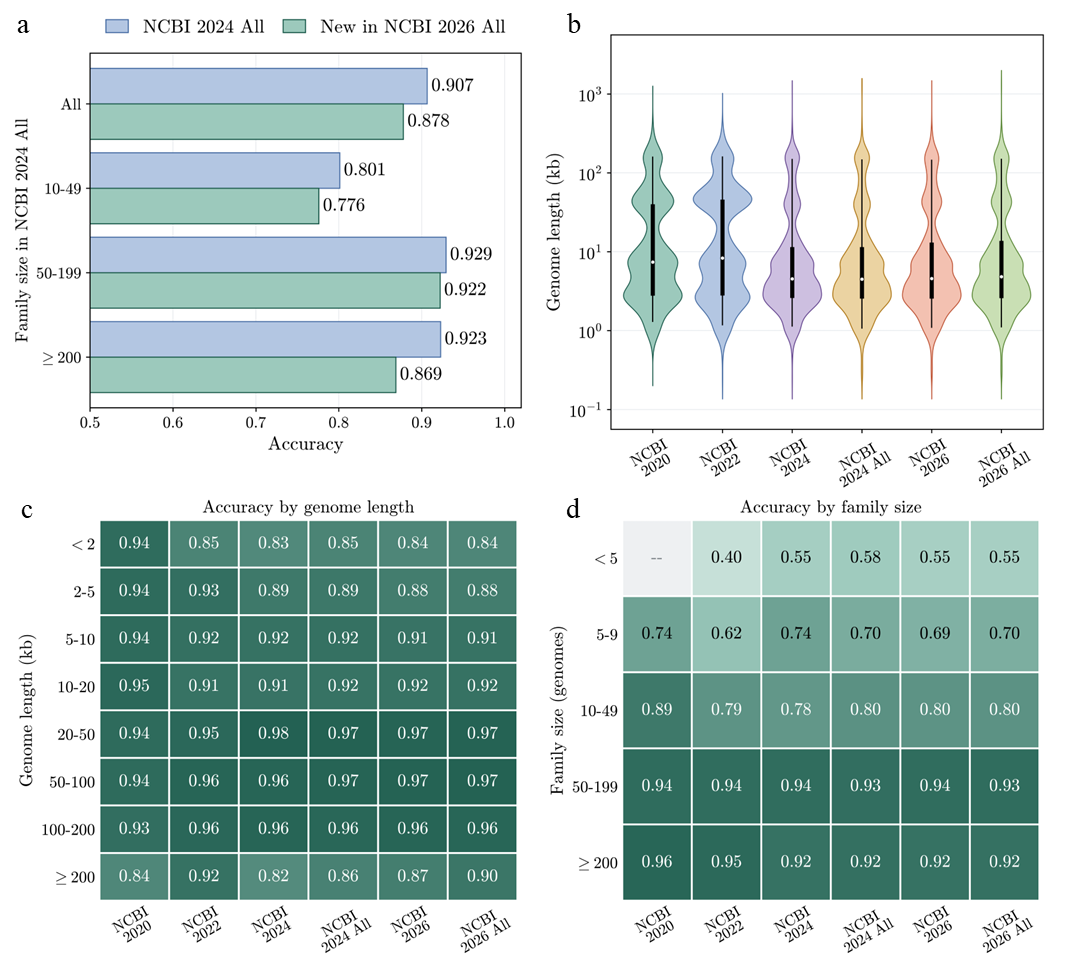}
\caption{Robustness and generalization of MPCA in viral classification. \textbf{a} Accuracy of MPCA on genomes added in NCBI 2026 All from families already in NCBI 2024 All, classified against NCBI 2024 All.
\textbf{b} Genome length distributions of the six NCBI datasets. 1-NN accuracy of MPCA by genome length \textbf{c} and by family size \textbf{d}.}
    \label{fig:viral_robustness_generalizability}
\end{figure}

To assess the generalization of MPCA to newly deposited viral genomes, we used NCBI 2024 All as the reference dataset and evaluated the model on 671 genomes newly included in NCBI 2026 All. in the evaluation, we excluded genomes shared by both releases and genomes belonging to families not represented in the reference dataset. MPCA maintained a consistent performance in the new genomes, as shown in Fig.~\ref{fig:viral_robustness_generalizability} \textbf{a}. To examine performance across family sizes, we grouped families by the number of genomes in the reference dataset. The accuracy was relatively close for both the subset and reference datasets for families with 50 to 199 genome sequences. For families with 10 to 49 genomes, accuracy decreased from 0.801 on
NCBI 2024 All to 0.776 on the newly included genomes, the lowest
accuracy among the family-size groups in this comparison. MPCA’s accuracy decreased by $5.4$ percentage points on newly deposited genomes from the largest families with at least 200 genomes. However, its performance on new genomes (ACC of $0.878$) remained comparable to that of NCBI 2024 All (ACC of $0.907$). 

Further analysis was done on all the NCBI datasets to investigate the robustness of our proposed model. Genome lengths varied widely across the NCBI datasets (Fig.~\ref{fig:viral_robustness_generalizability}\textbf{b}). In particular, the distributions are strongly right-skewed with $54\%$ to $73\%$ of the genomes in each dataset being shorter than 10~kb, while only $8\%$ to $10\% $ are 100~kb or longer; at most $0.1\%$ exceed 1~Mb. The 2024 and 2026 releases are shifted towards shorter genomes, with 66\% to 69\% of genomes between 1 and 10~kb compared with 51\% to 57\% in the 2020 and 2022 releases. Accuracy was generally high across genome-length groups (Fig.~\ref{fig:viral_robustness_generalizability}\textbf{c}), with the lowest values occurring for genomes at least 200~kb long (0.82-to 0.90 across datasets). Accuracy in the 20~kb to 200~kb groups ranged from 0.93 to 0.98. By family size (Fig.~\ref{fig:viral_robustness_generalizability}\textbf{d}), accuracy generally increased with the number of genomes in a family. It ranged from 0.40 to 0.58 for families with fewer than five genomes and was approximately 0.92 to 0.96 for families with at least 50 genomes. The group containing fewer than five sequences was unavailable for NCBI 2020, as indicated by the blank entry.

\subsection{Ablation Study}
In the MPCA model, we incorporate two filtration parameters: the distance $r$
between occurrences and a score threshold $t$, where the score is the local
sequence entropy of the surrounding window. To assess the contribution of each parameter, we constructed two single-parameter commutative algebra ablation models: SPCA-r and SPCA-t.
SPCA-r varies the distance filtration ($r \in \{0, 256, 512\}$~bp) at a fixed threshold. SPCA-t retains entropy filtration across $t \in \{0.94, 0.92, 0.90, 0\}$ while fixing the radius. Each ablation is therefore exactly one slice of the MPCA
bifiltration grid. Thus, the models differ only in their filtration schemes. We evaluated model variants on the Salmonella benchmark with results reported in Table~\ref{tab:ablation_variants}. SPCA-t achieved its highest mean purity of 0.9039 at $r=0$. Its performance declined
markedly at $r=256$ and $r=512$, with purities of 0.5082
and 0.4793, respectively. SPCA-r showed lower and more consistent
purity across the reported entropy thresholds, reaching 0.7247
at $t=0$ and 0.7243 at $t=0.90$, before declining to 0.6321
at $t=0.94$. MPCA outperformed all reported single parameter variants, exceeding
the best SPCA-t and SPCA-r results by 0.0485 and 0.2277,
respectively. These results show that both filtration parameters contribute to MPCA's
performance.

\begin{table}[!t]
\centering
\caption{Single-parameter ablations at every fixed value of the discarded
parameter evaluated on Salmonella benchmark.}
\label{tab:ablation_variants}
\begin{tabular}{llc}
\toprule
Model & Fixed parameter & Mean purity \\
\midrule
SPCA-t  & $r=0$      & 0.9039 \\
SPCA-t  & $r=256$    & 0.5082 \\
SPCA-t  & $r=512$    & 0.4793 \\
\midrule
SPCA-r & $t=0$      & 0.7247 \\
SPCA-r & $t=0.90$   & 0.7243 \\
SPCA-r & $t=0.92$   & 0.6564 \\
SPCA-r & $t=0.94$   & 0.6321 \\
\midrule
MPCA                   &         & \textbf{0.9524} \\
\bottomrule
\end{tabular}
\end{table}


\section{Discussion}
Accurate prediction and analysis of biological sequences is essential in molecular and computational biology. Biological sequence analysis spans tasks such as classification and evolutionary comparison. However, many existing methods are task-specific, computationally demanding, or rely on a single filtration parameter. These limitations restrict their ability to capture complementary sequence features across scales. These challenges underscore the need for methods that integrate positional sequence information and molecular context across these related tasks. MPCA represents each sequence through the positions of its $k$-mers and their local sequence context. Varying the distance and context thresholds together produces a bifiltration, which records how groups of occurrences form and merge across both parameters. Commutative algebra summarizes this structure through multigraded Betti numbers or the Hilbert function, yielding numerical features that can be used across sequence classification and genome comparison. In this way, MPCA provides a common mathematical framework for analyzing sequence organization across multiple scales.




\section{Methods}
Multiparameter persistence extends single parameter persistence homology by tracking the evolution of mathematical objects along several parameters simultaneously. In our discussion, we focus on the two parameter case, the definitions extend directly to any finite number of parameters. Unlike in the single-parameter
setting, multiparameter persistence modules generally do not admit a
complete classification by barcodes, motivating the use of algebraic
invariants~\cite{carlsson2007theory,botnan2023introduction}. In a
multigraded module representation, the Hilbert function records the
dimension of the module at each parameter index, while multigraded Betti
numbers record the multidegrees of generators, relations, and higher
syzygies in a minimal free resolution. These complementary summaries are
central to the algebraic study and computation of multiparameter
persistence~\cite{carlsson2009computing,lesnick2022computing}. We use this
commutative-algebra framework to represent and analyze the persistence
modules arising from our bifiltration.

\subsection{Bifiltrations and multiparameter persistence}\label{subsec:bifiltrations and multiparameter}

Let ${\mathbf{k}}$ be a field, $V$ be a finite
vertex set with $V=\{v_{1}, v_{2},\dots,v_{n}\}$ and $\Delta_{r,t}$ denote a simplicial complex on $V$ at parameter $(r,t)$. The simplicial complex $\Delta_{r,t}$ consists of faces, also known as simplices. A simplex with $q+1$ vertices is said to have dimension $q$. In particular, vertices are $0$-dimensional simplices, edges are $1$-dimensional simplices, and triangles are $2$-dimensional simplices. 

The filtration is indexed by a parameter space $P=\mathbb{R}_{\geq 0}\times[0,1],$
where the two coordinates correspond to the distance threshold $r$
and score threshold $t$. The space $P$ is equipped with the coordinatewise order 
\begin{equation}
    (r,t)\preceq(r',t') \text{ if and only if }r \leq r' \text{ and }t\geq t'.
\end{equation}
This order makes $P$ a partially ordered set. A bifiltration is a family of simplicial complexes satisfying
\begin{equation}
\Delta_{r,t}\subseteq\Delta_{r',t'}
\qquad\text{whenever}\qquad
(r,t)\preceq(r',t').
\end{equation}
Accordingly, increasing the distance threshold or decreasing the score
threshold parameter preserves all simplices already
present. The diagram
illustrates the inclusion maps on a finite parameter grid where each
square commutes.
\begin{equation*}
    \begin{tikzcd}[row sep=large, column sep=large]
\Delta_{r_0,t_0}
  \arrow[r, hook]
  \arrow[d, hook]
&
\Delta_{r_1,t_0}
  \arrow[d, hook]
\\
\Delta_{r_0,t_1}
  \arrow[r, hook]
&
\Delta_{r_1,t_1}
\end{tikzcd}
\qquad
r_0\leq r_1,\quad t_0\geq t_1.
\end{equation*}

For each degree $j$, the homology of $\Delta_{r,t}$ over the field $\mathbf{k}$ is given by 

\begin{equation}
M_j(r,t)=H_j(\Delta_{r,t};\mathbf{k}).
\end{equation}
Take $a=(r,t)$ and $b=(r',t')$. The inclusions $\Delta_{r,t}\subseteq\Delta_{r',t'}$ induce a linear
maps $\phi_{(a,b)}:M_j(a)\to M_j(b)$. The maps satisfy the following conditions
\begin{equation}
\phi_{a,a}=\operatorname{id}_{M_j(a)},
\qquad
\phi_{b,b'}\circ\phi_{a,b}=\phi_{a,b'}
\quad\text{for }a\preceq b\preceq b'.
\end{equation}

The resulting vector spaces and maps form a
bipersistence module indexed by $P$. The maps need not be injective since distinct connected components
can merge as the filtration increases.



\subsection{Multigraded Betti numbers via local Koszul complex}
For a field $\mathbf{k}$, let $R=\mathbf{k}[z_1,\ldots,z_m]$ be the polynomial ring corresponding to $m$ filtration parameters. The ring $R$ is equipped with the standard $\mathbb{Z}^m$-grading $\deg(z_i)=\mathbf{e}_i $ for $ i=1,\ldots,m,
$ where $\mathbf{e}_i$ is the $i$th standard basis vector.

A multigraded $R$-module $M$ is a direct sum of vector spaces,
\begin{equation}
    M=\bigoplus_{\alpha\in\mathbb{Z}^m}M_{\alpha},
\end{equation}
such that $R_{\eta}M_{\alpha}
\subseteq M_{\alpha+\eta}$ with $\eta=(\eta_1,\ldots,\eta_m) \in \mathbb{N}^m$. In particular, $z_{i}M_{\alpha}\subseteq M_{\alpha+e_{i}}$ for every $\alpha \in\mathbb{Z}^m$ and $1\leq i \leq m$. Let $M$ and $N$ be multigraded $R$-modules. A morphism of multigraded modules is an $R$-linear map
$\phi:M\to N$ such that $\phi(M_{\alpha})\subseteq N_{\alpha}$ for all $\alpha\in\mathbb{Z}^m.$ The category of $\mathbb{Z}^m$-indexed persistence modules is
equivalent to the category of $\mathbb{Z}^m$-graded $R$-modules.
In this correspondence, morphisms are degree-preserving $R$-linear maps.

To track multidegree information throughout a free resolution, each
free module is expressed as a direct sum of graded shifts of $R$. Let
$\alpha\in\mathbb{Z}^m$, the graded shift
$R(-\alpha)$ is given by
\begin{equation}
    R(-\alpha)_{\gamma}
=
R_{\gamma-\alpha}, \quad \text{for every }\gamma\in\mathbb{Z}^m.
\end{equation}
thereby assigning multidegree $\alpha$ to its free generator. A multigraded free resolution of $M$ is an exact chain complex
\begin{equation}
    \cdots\longrightarrow F_2
\xrightarrow{d_2} F_1
\xrightarrow{d_1} F_0
\longrightarrow M\longrightarrow 0,
\end{equation}
where each $F_i$ is a direct sum of graded shifts of $R$, and each
differential preserves multidegrees. The resolution is said to be minimal if
\begin{equation}
    d_i(F_i)\subseteq (z_1,\ldots,z_m)F_{i-1},
\text{ for } i\geq 1.
\end{equation}
Each finitely generated multigraded $R$-module admits a
minimal multigraded free resolution, unique up to graded isomorphism~\cite{oudot2024stability}. The terms of a minimal graded free resolution decompose to
\begin{equation}\label{eq:free_modules}
    F_i\cong
\bigoplus_{\alpha\in\mathbb{Z}^m}
R(-\alpha)^{\beta_{i,\alpha}(M)},
\end{equation}
the number $\beta_{i,\alpha}(M)$ is the multiplicity
of the shift $R(-\alpha)$ in homological degree $i$
and is the multigraded Betti number of $M$. Equivalently, the multigraded Betti numbers are given by
\begin{equation}
\beta_{i,\alpha}(M)
=
\dim_{\mathbf{k}}
\operatorname{Tor}^{R}_i(M,\mathbf{k})_{\alpha},
\end{equation}
where $\mathbf{k}\cong R/(z_1,\ldots,z_m)$, and the subscript
$\alpha$ denotes the component of multidegree
$\alpha$. The total $i$th Betti number is
\begin{equation}\label{eq: total ith Betti}
    \beta_i(M)
=
\sum_{\alpha\in\mathbb{Z}^m}
\beta_{i,\alpha}(M).
\end{equation}
This sum is finite for a finitely generated $R$-module and equals
$\operatorname{rank}_R F_i$ in its minimal free resolution. Thus,
$\beta_i(M)$ counts all free summands in homological degree $i$,
regardless of their multidegrees. The multiparameter persistence invariants summarize the multidegree distribution of generators and relations in a persistence module, providing algebraic descriptors of its structure across the filtration parameters.
\subsection{The Hilbert function of a multigraded module}
Let $R=\mathbf{k}[z_1,\ldots,z_m]$, with
$\deg(z_i)=\mathbf{e}_i$, and let $M$ be a finitely generated
$\mathbb{N}^m$-graded $R$-module. For each multidegree
$\alpha\in\mathbb{N}^m$, let $M_\alpha$ denote the homogeneous component
of degree $\alpha$. The Hilbert function of $M$ is
\begin{equation}
    \operatorname{HF}_M:\mathbb{N}^m\longrightarrow\mathbb{N}_0,
    \qquad
    \alpha\longmapsto \dim_{\mathbf{k}} M_\alpha.
\end{equation}
For this standard grading, the Hilbert function is eventually constant
and equals $\operatorname{rank}_R(M)$ for sufficiently large
multidegrees~\cite{harrington2019stratifying}. The Hilbert function is encoded by the multigraded Hilbert series, whose
coefficient at each monomial $z^\alpha$ is
$\operatorname{HF}_M(\alpha)$:
\begin{equation}
    H_M(z_1,\ldots,z_m)
    =
    \sum_{\alpha\in\mathbb{N}^m}
    \operatorname{HF}_M(\alpha)z^\alpha,
    \qquad
    z^\alpha=z_1^{\alpha_1}\cdots z_m^{\alpha_m}.
\end{equation}
Since the Hilbert series is additive across short exact sequences, a finite
graded free resolution
$0\to F_s\to\cdots\to F_1\to F_0\to M\to 0$
gives
\begin{equation}
    H_M(z_1,\ldots,z_m)
    =
    \sum_{i=0}^{s}(-1)^i H_{F_i}(z_1,\ldots,z_m).
    \label{eq:hilbert_series_resolution}
\end{equation}
By the Hilbert syzygy theorem, this resolution is finite, with $s\leq m$.
For the standard multigrading,
\begin{equation}
    H_{R(-\gamma)}(z_1,\ldots,z_m)
    =
    \frac{z^\gamma}{\prod_{j=1}^{m}(1-z_j)}.
\end{equation}
Using the decomposition in Eq.~\ref{eq:free_modules} and comparing
coefficients of $z^\alpha$ gives
\begin{equation}
    \operatorname{HF}_M(\alpha)
    =
    \sum_{i=0}^{s}(-1)^i
    \sum_{\substack{\gamma\in\mathbb{N}^m\\\gamma\leq\alpha}}
    \beta_{i,\gamma}(M).
    \label{eq:hilbert_from_Betti}
\end{equation}
Thus, the
multigraded Betti numbers determine the Hilbert function, while the
Hilbert function records only the resulting dimension at each degree\cite{oudot2024stability}.

\subsection{Nucleotide k-mer positions and occurrence representation}
Let $\mathcal{A}=\{A,C,G,T\}$ denote the DNA alphabets of $k$-mer size 4, respectively. Every nucleotide in $\mathcal{A}$ is encoded by an integer according to $A \mapsto 0$,
$C \mapsto 1$, $G \mapsto 2$ and $T \mapsto 3$. Thus each alphabet defines $256$ possible $4$-mers. For a genome sequence $\mathcal{G} = g_0 g_1 \cdots g_{L-1}$ of length $L$, we generate $4$-mers using a sliding window that advances by one nucleotide. This procedure yields $L-k+1$ overlapping windows. Each window is then assigned an integer code according to its four encoded nucleotides. For example, the sequence $\mathcal{G}=\texttt{ACGTACGT}$ produces the
windows \texttt{ACGT}, \texttt{CGTA}, \texttt{GTAC}, \texttt{TACG},
and \texttt{ACGT}. Using the above encoding, the window \texttt{ACGT} has code $0\cdot4^3+1\cdot4^2+2\cdot4+3=27$ and occurs at positions $0$ and $4$.

For every $\mathbf{x}\in\mathcal{A}^k$, we define its occurrence set in
$\mathcal{G}$ by
\begin{equation}\label{eq:occurrence-set}
    S_{\mathbf{x}}(\mathcal{G})
    =
    \left\{
        i\in\{0,\ldots,L-k\} :
        g_i g_{i+1}\cdots g_{i+k-1}=\mathbf{x}
    \right\}.
\end{equation}
Each genome is represented by the corresponding 256 position sets. Consequently, the example sequence has
$S_{\texttt{ACGT}}(\mathcal{G})=\{0,4\}$. The occurrence position sets $S_{\mathbf{x}}(\mathcal{G})$ record the
locations of each 4-mer along the sequence. This technique preserves the positional
information that is not captured by occurrence counts alone.


We assign a real valued score to each valid $k$-mer occurrence position $i\in S_{\mathbf{x}}(\mathcal{G})$. A natural choice is to use position index $i$, which indicates where each 4-mer is located in the genome. However, the position alone does not capture the local sequence context at that site. To address this, we assign an additional real valued score $s(i)\in [0,1]$ that describes the local context surrounding position $i$.

Let
$\hat{p_{i}}$ denote the proportion of valid
4-mer windows in the local context around position $i$ that equal
$\mathbf{x}$. We calculate the normalized local Shannon entropy~\cite{shannon1948mathematic} as
\begin{equation}\label{eq:shannon}
    s(i)
    =
    -\frac{1}{\log_2 256}
    \sum_{\mathbf{x}\in\mathcal{A}^{4}}
    \widehat{p}_{i,\mathbf{x}}
    \log_2 \widehat{p}_{i,\mathbf{x}},
\end{equation}
where $\widehat{p}_{i,\mathbf{x}}$ is the proportion of valid local
4-mer windows around position $i$ that equal $\mathbf{x}$. Terms with
zero frequency are defined to contribute zero. This score serves as the second parameter in our multiparameter filtration. After grouping all $k$-mer occurrences by their motif types, we compute the distance matrix among the occurrences. For any two positions
$i,j\in S_{\mathbf{x}}(\mathcal{G})$, their distance is
\begin{equation}
d^{\mathbf{x}}(i,j)=|i-j|.
\label{eq:occurrence-distance}
\end{equation}
Thus, the distance measures the separation between two occurrences of
the same $k$-mer along the sequence. These distances define the positional relationships
among occurrences and are used in the subsequent filtration
construction.

\subsection{Construction of the Vietoris--Rips bifiltration}

To capture both the spatial organization of $k$-mer occurrences and the influence of local sequence context, we construct a Vietoris--Rips bifiltration for each $k$-mer. The bifiltration is indexed by a distance threshold $r$ and a score threshold $t$, where simplices connect eligible occurrences that occur within distance $r$ of one another. For each $k$-mer $\mathbf{x}$, the occurrence position set
$S_{\mathbf{x}}(\mathcal{G})$ provides the vertices for a
Vietoris--Rips construction. Each occurrence position $i$ has an
associated score $s(i)\in[0,1]$ and pairwise distances 
$d^{\mathbf{x}}(i,j)$. For a given score threshold $t$, define the set of eligible
occurrences as
\begin{equation}
X_{\mathbf{x}}(t)
=
\{i\in S_{\mathbf{x}}(\mathcal{G}):s(i)\geq t\}.
\end{equation}
Thus, decreasing $t$ retains the existing vertices and may add further
occurrences.

For distance threshold $r\geq 0$, the Vietoris--Rips complex is given by
\begin{equation}
K_{\mathbf{x}}(r,t)
=
\left\{
\sigma\subseteq X_{\mathbf{x}}(t):
d^{\mathbf{x}}(i,j)\leq r
\text{ for all }i,j\in\sigma
\right\}.
\end{equation}
A simplex is therefore included when each of its vertices meets the
score threshold and every pair of vertices is within distance $r$.
Consequently, if $r\leq r'$ and $t\geq t'$, then
\begin{equation}
K_{\mathbf{x}}(r,t)\subseteq K_{\mathbf{x}}(r',t').
\end{equation}
 The inclusions $K_{\mathbf{x}}(r,t)\hookrightarrow K_{\mathbf{x}}(r',t')$ induce linear maps on homology. The complexes $K_{\mathbf{x}}(r,t)$ thus form a bifiltration under the
parameter order defined above. As $r$ increases and $t$ decreases, additional occurrences and simplices enter the complexes, producing a nested family that provides the input to the subsequent multiparameter feature construction.

\subsection{Multiparameter commutative algebra feature generation}
MPCA architecture is applied to two tasks, including viral family classification and phylogenetic reconstruction, using viral and bacterial genome sequences. In each application, we build feature representations that capture the relevant sequence information.

For viral
classification task and Salmonella analysis, each genome is represented by features generated separately for its 256 possible $k$-mers.  At each $4$-mer
occurrence, we calculate the Shannon entropy score using Eq.~\ref{eq:shannon} over a window of
$\pm 256$ bp. We then construct a Vietoris--Rips complex using the distance and Shannon entropy filtration parameters. The bifiltration is evaluated at thresholds $ r \in \{0,256,512\}$ and $t \in \{0.94,0.92,0.90,0\}$. The resulting vector spaces and inclusion maps form an $H_0$
persistence module, from which the local Koszul complex gives the
multigraded Betti numbers $\beta_0$ and $\beta_1$. Here, the
subscripts refer to the Koszul homological degrees, $\beta_0$
describes the module generators, while $\beta_1$ describes their
first relations.  The final feature vector records the Betti summaries for each dimension using 5 statistics. For the finite index set $\mathcal{I}\subseteq\mathbb{Z}^m$
corresponding to the bifiltration grid, we record; total $i$th Betti number ($\beta_i(M)$), support size ($supp_{i}(M)=|\{ \alpha \in \mathcal{I} : \beta_{i, \alpha}>0\}|$),  mean distance grid index \big($\bar a_{i}=\frac{1}{\beta_i(M)}
\sum_{\alpha \in\mathcal{I}}
a\,\beta_{i,\alpha}(M),$ where $\alpha=(a,b)\in\mathcal{I}$\big),  mean score grid
index \big($ \bar b_{i}=\frac{1}{\beta_i(M)}
\sum_{\alpha \in\mathcal{I}}
b\,\beta_{i,\alpha}(M)$\big) and spread \big($\sigma_i^2=\frac{1}{\beta_i(M)}\sum_{\alpha \in\mathcal{I}} \beta_{i,\alpha}\bigl[(a-\bar a_i)^2+(b-\bar b_i)^2\bigr]$\big). Of the five summaries, only the total Betti number $\beta_i(M)$ is extensive in sequence
length. The mean indices and the spread are normalized by $\beta_i(M)$ by construction and
the support size is bounded by $|\mathcal{I}|$. For the Salmonella analysis we therefore divide $\beta_i(M)$ of each $4$-mer by the number of valid $4$-mers in the genome. While viral genome size varies with family and is itself informative, all 294
Salmonella genomes belong to a single species and their range in length
(approximately 1.0 to 6.1 Mb) reflects assembly completeness rather than biology. The features are then concatenated to form a feature vector of dimension $2560$ per genome.

For the phylogenetic analysis and the bacterial analysis, we use the same $4$-mer-specific
Vietoris--Rips bifiltration construction employed for viral classification, but with a
narrower entropy window and a finer parameter grid. The local Shannon entropy of each
$4$-mer occurrence is computed over a window of $\pm 32$ bp. The distance parameter is
evaluated at 19 threshold values,
$$r\in\{0,1,2,4,8,16,32,64,96,128,192,256,384,512,768,1024,1536,2048,4096\},\text{ bp}$$
while the entropy parameter has $11$ thresholds,
$t\in\{0.95,0.90,0.85,0.80,0.75,0.70,0.60,0.50,0.40,0.20,0\}.$ At each point in the
parameter grid, we record the dimension of $H_0$ as the feature value, that is, the Hilbert
function of the $H_0$ persistence module. Because this dimension is extensive in sequence
length, each value is divided by the number of valid $4$-mers in the genome. The features obtained across all
parameter pairs and 256 distinct $4$-mers are then concatenated to form a 53,504-dimensional
feature vector for each genome.




\section*{Supporting Information}

The Supporting Information provides dataset descriptions, sample counts, curation and preprocessing details for viral classification and phylogenetic analysis. It also presents additional benchmark comparisons for viral analysis and bacterial analysis.

\section*{Conflicts of Interest}
The authors declare no competing financial interests.

\section*{Data availability}

Viral genome records were obtained from the NCBI Virus database
(\url{https://www.ncbi.nlm.nih.gov/labs/virus/vssi/})~\cite{brister2015ncbi}. The preprocessed
NCBI benchmark datasets are available through Zenodo at
\url{https://zenodo.org/records/19655917}, and the processed NCBI 2026
datasets generated for this study are available at
\url{https://zenodo.org/records/22849345}.



\section*{Acknowledgments}
 This work was supported in part by NIH Grant R01AI164266 and the Georgia Research Alliance.  

\section*{Declaration of AI Usage}
The authors used ChatGPT (OpenAI) and Claude to assist with code debugging, language proofreading, and language editing during manuscript preparation. The authors reviewed all suggested changes and are responsible for the final article.
 
%
\bibliographystyle{unsrt}
\bibliography{references}

\end{document}